\documentclass[fontsize=9pt,twocolumn,a4paper,DIV=15,BCOR=0mm]{scrartcl}
\usepackage[utf8]{inputenc}
\usepackage[T1]{fontenc}

\usepackage{xcolor}
\usepackage{lineno}
\usepackage{siunitx}
\usepackage{graphicx}
\usepackage{soul}
\usepackage{xcolor}
\usepackage[
  backend=biber,
  style=phys,        
  sorting=none,         
  maxbibnames=3,        
  minbibnames=3,        
  giveninits=true,      
  doi=false,            
  url=false,            
  isbn=false,
  eprint=false
]{biblatex}
\AtEveryBibitem{\clearfield{issn}}   
\AtEveryBibitem{%
  \clearlist{language}
  \clearfield{langid}%
  \clearfield{hyphenation}%
  \clearfield{langidopts}%
}

\definecolor{myred}{rgb}{1, 0.8, 0.8}
\definecolor{myyellow}{rgb}{1, 1, 0.8}
\definecolor{mygreen}{rgb}{0.8, 1, 0.8}

\DeclareSIUnit\bar{bar}

\KOMAoptions{abstract=false}          
\AtBeginEnvironment{abstract}{\bfseries}  

\AtEndEnvironment{abstract}{%
  \par\vspace{0.4em}%
  \noindent\rule{\linewidth}{0.5pt}
  \par\vspace{1em}%
}

\title{Simple and efficient scheme for tunable temporal compression of a high average power frequency-doubled Yb laser}

\author{
  Felix Selz$^{1,*}$, Gaspard Beaufort$^{2}$, Ulrich Bangert$^{1}$,
  Ferdinand Bergmeier$^{1}$, Pascal \\
  Pessier$^{1}$,
  Anne-Lise Viotti$^{2}$, Lukas Bruder$^{1}$ \\[4pt]
  \small $^1$\textit{Institute of Physics, University of Freiburg, Hermann-Herder-Str. 3, 79104 Freiburg, Germany} \\
  \small $^2$\textit{Department of Physics, Lund University, P.O. Box 118, SE-22100 Lund, Sweden} \\
  \small $^*$\texttt{felix.selz@physik.uni-freiburg.de}
}

\date{}
\begin{document}
\maketitle

\begin{abstract}
We demonstrate a simple and highly efficient, one-stage compression scheme for a frequency-doubled, high-average-power Yb laser operating at \SI{518}{\nm}.
Using a pressurized argon gas tube, we achieve spectral broadening through self-phase modulation of the frequency-doubled fundamental. 
The broadened pulses are subsequently compressed using a single pass through a pair of transmission gratings. 
With this setup, we obtain pulses as short as \SI{36}{\fs} at a pulse energy of \SI{286}{\micro\joule}, while preserving \textgreater \SI{92}{\%} of the initial \SI{518}{\nm} pulse energy and achieving an overall conversion efficiency of \textgreater \SI{49}{\%} from the fundamental pulse energy at \SI{1036}{\nm}. 
The compression factor can be readily tuned by adjusting the gas pressure and the grating separation, without requiring realignment of the optical setup. 
The high tuning flexibility, low equipment costs and simple implementation make the scheme suitable for a wide range of applications.
\end{abstract}

\section{Introduction}
The rapid development of ytterbium-based laser systems, driven by their high average powers, high repetition rates, and excellent noise characteristics, has created a growing demand for post-compression techniques for the typically \textgreater \SI{200}{\fs}-long fundamental pulses in the near-infrared. Generating pulses with durations of only a few tens of femtoseconds is essential for many emerging ultrafast applications, including high-harmonic generation~\cite{hu_ultrafast_2026, klas_unleashing_2025}, time-resolved spectroscopy~\cite{maiuri_ultrafast_2020, pini_3-fs-resolved_2026, sen_few-femtosecond_2026}, resonant dispersive-wave emission~\cite{travers_optical_2024}, and plasma physics and laser-driven fusion~\cite{patnaik_progress_2025}. 
Recently, there has also been growing interest in generating short pulses at the second-harmonic output of Yb-based lasers at \SI{518}{\nm}. This shorter wavelength is beneficial for applications such as high-flux extreme-ultraviolet laser sources~\cite{comby_cascaded_2019} and few-cycle deep-ultraviolet pulse generation~\cite{sabbah_ultra-low_2024}.\\
The high repetition rates of Yb-based systems are particularly advantageous for single-event counting techniques, such as time-resolved photoelectron--photoion coincidence spectroscopy~\cite{srinivas_high-repetition_2022}. In photoelectron spectroscopy, the goal is often to resolve the fastest photoinduced dynamics~\cite{pini_3-fs-resolved_2026, sen_few-femtosecond_2026}, which motivates the use of the shortest possible pulses. However, the Fourier-transform limit imposes a fundamental trade-off between temporal and spectral resolution. Depending on the dynamics under investigation, one may prioritize spectral resolution to resolve narrow spectral features or temporal resolution to capture fast dynamics. It would therefore be advantageous to implement a compression scheme in which this trade-off can be readily tuned.\\
Ideally, a compression scheme should be simple, efficient, and capable of handling both high pulse energies and high average powers. Most established approaches first broaden the pulse spectrum through self-phase modulation (SPM) in a nonlinear medium, such as a noble gas or glass. The broadened pulses are then compressed using dispersion-control elements, such as chirped mirrors, prism pairs, or gratings~\cite{viotti_multi-pass_2022}. Common approaches at \SI{1036}{nm} as well as \SI{518}{nm} employ multipass cells (MPCs)~\cite{hariton_multipass_2022, karst_22-w_2023, schonberg_efficient_2026} or hollow-core fibers (HCFs)~\cite{xia_generation_2008, descamps_high-power_2021, klas_ultra-short-pulse_2021} in combination with chirped mirrors, enabling compression to pulse durations of a few tens of femtoseconds. However, these systems can be expensive, and adjusting the pulse duration often requires substantial realignment of the setup. More recently, Travers \textit{et al.} demonstrated that soliton dynamics in gas-filled HCFs can be exploited to generate self-compressed ultrashort pulses~\cite{travers_high-energy_2019}. Although this approach eliminates the need for a separate post-compression stage, it offers only very limited control over the resulting spectral bandwidth and pulse duration.\\
Here, we demonstrate a highly efficient compression scheme for the frequency-doubled output of a Yb laser at \SI{518}{\nm}, with a tunable pulse duration that can be adjusted without changing the beam path. The scheme exploits SPM in a pressurized argon gas tube, followed by a single pass through a pair of transmission gratings. 
This scheme is simple, cost-effective and can handle high average power in the visible spectral domain. By tuning the gas pressure and adjusting the respective negative dispersion introduced by the grating compressor, we can readily tune the compression factor, providing a flexible platform for a wide range of applications. With this setup, we obtain pulses as short as \SI{36}{\fs} at a pulse energy of \SI{286}{\micro\joule}, while preserving \textgreater \SI{92}{\%} of the initial \SI{518}{\nm} pulse energy after the SHG process, and achieving an overall conversion efficiency of \textgreater \SI{49}{\%} from the fundamental pulse energy at \SI{1036}{\nm}. 
Even shorter pulses may be achieved in a cascaded approach adding additional gas tubes, which makes the approach very flexible~\cite{tsai_nonlinear_2022, zhang_characterizing_2024, sobolev_terawatt-level_2024, liu_high-repetition-rate_2026}.

\begin{figure}[t]
\centering
\includegraphics{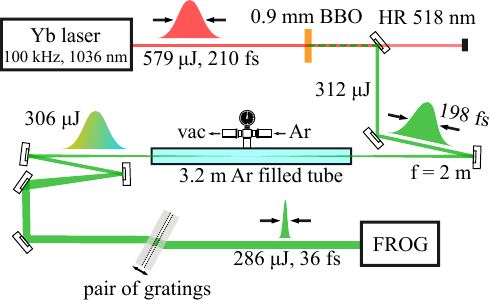}
\caption{Experimental setup. HR: high-reflection mirror, FROG: frequency-resolved optical gating, BBO: Beta-Barium Borate crystal}
\label{fig:Exp_setup}
\end{figure}

\section{Methods}
Figure \ref{fig:Exp_setup} illustrates the experimental setup. A commercial Yb laser delivers \SI{579}{\micro\joule} pulses at a \SI{100}{kHz} repetition rate, centered at \SI{1036}{\nm}. The pulses have a measured duration of \SI{210}{\fs} and a Fourier-transform limit (FL) of \SI{160}{\fs}.\\
As a first step, the collimated fundamental beam is frequency-doubled in a \SI{0.9}{\mm}-thick Beta-Barium Borate (BBO) crystal cut at \SI{23.8}{\degree}, and the residual fundamental light is removed using high-damage-threshold dielectric mirrors. Utilizing a \SI{0.9}{\mm}-thick BBO crystal optimizes the SHG efficiency to \SI{54}{\%} while simultaneously ensuring a sufficiently wide acceptance angle for the entire fundamental bandwidth.\\
Next, the \SI{518}{\nm} pulses are spectrally broadened via SPM in a pressurized argon tube. The tube consists of a simple \SI{3.2}{\m}-long, \SI{19}{\mm}-diameter stainless-steel tube with \SI{1}{\mm}-thick UV-grade fused-silica optical windows arranged at Brewster's angle to minimize losses at the entrance and exit. Through a gas connection, the tube can either be evacuated using a connected vacuum pump or pressurized with argon gas. In this configuration, the argon pressure can be continuously adjusted from \SI{1}{\bar} to \SI{4}{\bar}, with the maximum pressure limited by the thickness of the optical windows.\\
The \SI{518}{\nm} beam is coupled into the gas tube using a concave mirror with a focal length of \SI{2}{\m}, resulting in a loose focus inside the tube. This provides a long interaction region with peak intensities sufficient to drive strong SPM in the argon gas while simultaneously preventing ionization-induced losses. The continuously tunable argon pressure allows to precisely control the amount of spectral broadening introduced to the pulses. Notably, a small amount of SPM is still introduced even when the tube is evacuated, originating from the fused-silica windows at the entrance and exit of the tube.\\
Finally, the pulses are compressed in a single pass through a pair of transmission gratings with \SI{2500}{lines/mm}. The high line density results in a very small gap between the gratings, minimizing the spatial dispersion introduced to the beam by the grating pair. An anti-reflection coating is applied to the rear surfaces of the grating substrates to minimize reflection losses, and the distance between the gratings can be finely adjusted using a micrometer stage.\\
Between the tube output and the grating compressor, a telescope expands the \SI{518}{\nm} beam. This serves two purposes: first, it avoids additional SPM later in the beam path, especially in the second grating substrate, where the pulse is already compressed; second, it further minimizes the spatial dispersion introduced to the beam after a single pass through the grating pair. In this configuration, we omit a double-pass geometry for the gratings because the induced spatial dispersion is minimal and negligible for our applications. Nevertheless, a double-pass geometry can easily be implemented to achieve a completely spatial-dispersion-free scheme.\\
To characterize the pulses, we use a second-harmonic-generation frequency-resolved optical gating (SHG-FROG) with a thin (\SI{5}{\micro\metre}) BBO crystal.

\begin{figure}[t]
\centering
\includegraphics[width=0.98\linewidth]{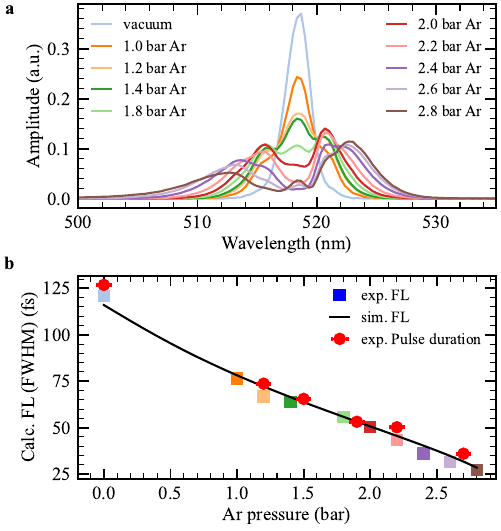}
\caption{(a) Measured tube output spectra at different argon pressures ranging from vacuum to \SI{2.8}{\bar}. (b) The corresponding temporal FWHM of the Fourier transformed experimental spectra (cubes) as well as the FWHM of the Fourier transformed simulated spectra (triangles). Additionally, the retrieved pulse durations from FROG measurements at different pressures are shown (circles).}
\label{fig:spectral_broadening}
\end{figure}

\section{Results and Discussion}
Figure \ref{fig:spectral_broadening}a shows the broadened spectra of the \SI{518}{\nm} pulses after transmission through the gas tube. The increasing spectral broadening with rising pressure is clearly visible, reaching a bandwidth of approximately \SI{13}{\nm} full-width at half maximum (FWHM) around \SI{518}{\nm} at an argon pressure of \SI{2.8}{\bar}. Above this pressure, the onset of ionization limits the spectral broadening achievable in a single pass through the tube. As ionization is accompanied by substantial fluorescence, the onset of this regime can be identified by visible stray light exiting the tube, a drop in transmitted power at the 
tube output, and characteristic rising flanks at the edges of the broadened spectrum. Figure \ref{fig:spectral_broadening}b shows the FWHM of the calculated FL pulses (colored squares) corresponding to the spectra in Fig. \ref{fig:spectral_broadening}a. The calculated pulse duration decreases continuously, reaching approximately \SI{30}{\fs} at \SI{2.8}{\bar}. This demonstrates the potential for substantial pulse compression using a single pass through the pressurized tube.\\

\begin{figure}[h]
\centering
\includegraphics[width=0.97\linewidth]{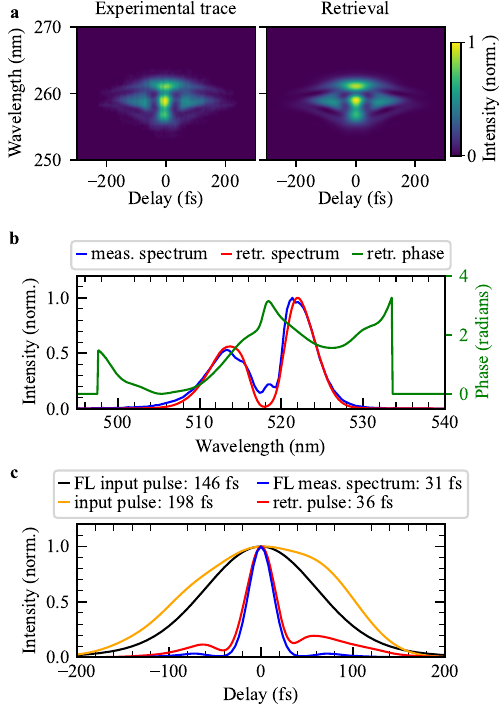}
\caption{(a) Measured (left) and retrieved (right) FROG traces of a compressed pulse at an argon pressure of \SI{2.7}{\bar}. (b) Measured spectrum of the pulses after transmission through the pressurized tube (blue), together with the spectrum (red) and phase (green) retrieved from the FROG measurement. (c) Measured temporal intensity profile of the pulses before transmission through the pressurized tube (orange) and its calculated FL profile (black), together with the FL profile calculated from the measured broadened spectrum at an argon pressure of \SI{2.7}{\bar} (blue) and the temporal intensity profile (red) retrieved from the FROG measurement.}
\label{fig:FROG_recon}
\end{figure}

We simulated the propagation of the beam in the tube using the SISYFOS code \cite{arisholm_simulation_2021}. The input is a Fourier-limited Gaussian pulse and Gaussian spatial mode, with a duration of \SI{146}{fs} and a focus radius of \SI{225}{\micro\metre}. Other parameters are the same as in the experiment. The code accounts for nonlinear effects in the entrance windows of the tube as well as in the argon gas inside the tube. Figure~\ref{fig:spectral_broadening}b shows the FL of the simulated pulses obtained for different argon pressures, which match the experiment very well.\\
In the experiment, the broadened spectrum becomes increasingly unstable for pressures $\geq$\SI{2.8}{\bar} due to the observed ionization onset. This aligns with the simulation showing self-focusing during the beam propagation for argon pressures above \SI{3}{bar}, which potentially increases the peak intensity above the ionization limit of argon. While ionization is not accounted for in the simulation, it could be the source of the instabilities observed in the experiment.\\

To avoid these instabilities in the spectrum, an operating pressure of \SI{2.7}{\bar} was chosen for the demonstration of the shortest possible pulse duration achievable with this setup. The FROG measurement at this pressure and after transmission through the grating compressor is shown in Fig. \ref{fig:FROG_recon}. Figure \ref{fig:FROG_recon}a shows the experimental (left) and the retrieved (right) FROG traces. Comparing both traces, the retrieval algorithm (FROG, Femtosoft Technologies, LLC) reproduces the measured trace in very good agreement.\\
The spectrum (red) and corresponding phase (green) retrieved from the FROG measurement are shown in Fig. \ref{fig:FROG_recon}b. Also shown is the measured spectrum of the frequency-doubled \SI{518}{\nm} pulses after the grating compressor (blue). The good agreement between the measured and retrieved spectra confirms that the experimental FROG setup and the retrieval algorithm are suitable for characterizing the compressed pulses.\\
Figure \ref{fig:FROG_recon}c shows the corresponding temporal intensity profiles. The retrieved intensity envelope of the compressed pulse (red) exhibits an FWHM of \SI{36}{\fs}, which is approximately 1.16 times the FWHM of the FL of the measured spectrum (blue) of \SI{31}{\fs}. This corresponds to a compression factor of approximately 5.5 relative to the \SI{198}{\fs}-long \SI{518}{\nm} pulse before entering the tube (orange) and a factor of approximately 4 relative to the corresponding calculated FL pulse duration of \SI{146}{\fs} (black).\\
It can be seen that the retrieved pulse exhibits an asymmetric shape with side lobes, which are most likely caused by third-order dispersion that cannot be fully compensated by the grating compressor. The integrated area within the main pulse accounts for \SI{65}{\%} of the total pulse energy. By accepting a slightly longer pulse duration, this fraction can be increased to \SI{70}{\%} for pulse durations exceeding \SI{38}{\fs} and to \SI{75}{\%} for pulse durations exceeding \SI{40}{\fs}. This trade-off between pulse duration and the energy contained in the main pulse may be important for applications such as high-harmonic generation, where only the pulse energy in the main pulse contributes to the process.\\

The energy throughput of the entire setup was monitored at each stage, starting with a pulse energy of \SI{579}{\micro\joule} at \SI{1036}{\nm} at the laser exit. Importantly, by implementing the frequency-doubling before the spectral broadening and pulse compression steps, we can employ a \SI{0.9}{mm} thick BBO crystal without clipping the narrow-band fundamental spectrum. This yields a SHG efficiency of \SI{54}{\%}, corresponding to a pulse energy of \SI{312}{\micro\joule} at \SI{518}{\nm} after frequency doubling and separation of the residual fundamental pulse.
At the maximum operating pressure of \SI{2.7}{\bar}, the pulse energy decreases to \SI{306}{\micro\joule} after passing through the tube, corresponding to a transmission of \SI{98}{\%}. After passing through the telescope and the transmission gratings, the compressed pulses have a remaining energy of \SI{286}{\micro\joule}. This corresponds to an overall transmission of \SI{92}{\%} for the compression stage at \SI{518}{\nm} and an overall conversion efficiency of \SI{49}{\%} from the uncompressed fundamental pulses at \SI{1036}{\nm} to the compressed pulses at \SI{518}{\nm}.\\

We discussed before that the single pass through the grating pair introduces a small spatial dispersion. Importantly, this spatial dispersion in the collimated beam should not influence the spatio-spectral distribution in the focus. However, single pass gas tubes are known to introduce spatio-spectral inhomogeneities in the focus, especially when using hard focusing conditions \cite{zhang_characterizing_2024}.  Even though we use a loose focus in our setup, we checked the spatio-spectral distribution of the focus behind the compressor.  We measured the spectrum at different positions in the focus using a pinhole and found only very minor distortion on the spectral intensity distribution, which was also confirmed by the nonlinear pulse propagation simulations. This effect could be further reduced by distributing the overall compression factor across multiple passes through the gas cell, as demonstrated in cascaded approaches~\cite{zhang_characterizing_2024, tsai_nonlinear_2022, sobolev_terawatt-level_2024}.\\

Figure \ref{fig:spectral_broadening} showed that controlling the gas pressure provides a simple and continuous means of tuning the pulse bandwidth without realigning the beam path. With our setup, we can continuously vary the FL pulse duration from \SI{122}{\fs} down to $\approx$\SI{30}{\fs} by adjusting the pressure. 
The shortest pulse durations obtained after compression at different pressures are shown in Fig. \ref{fig:spectral_broadening}b in red. The compressed pulse durations remain close to the FL across the whole investigated pressure range. Starting from $\approx$\SI{127}{\fs}, we can continuously tune the pulse duration down to \SI{36}{\fs}. The required adjustment of the grating separation is only $\approx$\SI{500}{\micro\metre}, resulting in a negligible lateral shift of the beam path. This allows us to vary the pulse bandwidth and duration during experiments without realigning the optical setup; only minor adjustments to the experimental focus may be necessary. This tunability is an advantage over compression schemes based on chirped mirrors, for which changing the compression conditions often requires substantial realignment.\\
Scaling compression schemes to high average powers and high repetition rates is challenging. At average powers of several tens of watts, optical components are subjected to substantial thermal loads, while shorter wavelengths increase the potential for multiphoton absorption in optical materials. High average powers can also cause detrimental thermal effects, such as thermal lensing. The simplicity of our setup, which employs only a small number of optical components, helps mitigate these challenges. Long-term tests at the full repetition rate demonstrated robust and stable operation without observable optical damage, supporting the practical applicability of this approach.\\
Notably, we observe an even better performance of the setup at a repetition rate of \SI{1}{\kHz} than at \SI{100}{\kHz}. At \SI{1}{\kHz}, we achieved greater spectral broadening in the pressurized argon tube, corresponding to an FL pulse duration of \SI{25}{\fs}. This behavior suggests that cumulative gas heating may already play a significant role at \SI{100}{\kHz}, lowering the effective ionization threshold and limiting the achievable spectral broadening~\cite{koehler_post-recombination_2021}. At \SI{1}{\kHz}, the pulses were compressed to a duration of \SI{31}{\fs}, exhibiting a temporal profile very similar to that shown in Fig. \ref{fig:FROG_recon}c.

\section{Conclusion and Outlook}
In summary, we have demonstrated a simple and highly efficient compression scheme for the frequency-doubled output of a Yb laser at \SI{518}{\nm}. By exploiting SPM in a pressurized argon gas tube, followed by a single-pass through a pair of gratings, we obtain pulses with a duration of \SI{36}{\fs} and an energy of \SI{286}{\micro\joule}. This preserves \SI{92}{\%} of the initial \SI{518}{\nm} pulse energy and amounts to an overall conversion efficiency of \SI{49}{\%} from the fundamental pulse energy at \SI{1036}{\nm}. The FL pulse duration can be readily tuned from \SI{122}{\fs} to \SI{31}{\fs} by adjusting the gas pressure, and compression close to the FL can be achieved simply by adjusting the grating separation. Hence, only a single mechanical parameter needs to be changed in the optical setup, with essentially no effect on the beam properties or beam path. This makes switching between different pulse durations particularly convenient and renders the setup highly versatile for a wide range of applications. Furthermore, the single compression stage can readily be cascaded with additional gas tubes or hollow-core-fiber stages to achieve even shorter pulse durations~\cite{zhang_characterizing_2024, tsai_nonlinear_2022, sobolev_terawatt-level_2024, liu_high-repetition-rate_2026}.

\section*{Backmatter}
\subsection*{Funding}
European Research Council (ERC) Starting Grant MULTIPLEX (101078689), Funding from Deutsche Forschungsgemeinschaft RTG
2717, Swedish Research Council (Grant No. 2022-03519), Swedish Foundation for Strategic Research (Grant No. FFL24-0144), Åforsk through the Swedish Foundations’ Starting Grant (Grant RAVIOLI)

\subsection*{Acknowledgment}
We thank Christoph M. Heyl for helpful discussions.
Portions of this work were presented at the International Conference on Ultrafast Phenomena in 2026, "Simple and efficient compression scheme of high power laser pulses from a frequency doubled Yb laser".

\subsection*{Disclosures}
The authors declare no conflicts of interest.

\subsection*{Data availability}
The experimental and simulation data included in this work are available on the open repository: \textit{Accession codes will be available before publication}.


\printbibliography

@article{sobolev_terawatt-level_2024,
	title = {Terawatt-level three-stage pulse compression for all-attosecond pump-probe spectroscopy},
	volume = {32},
	copyright = {© 2024 Optica Publishing Group},
	issn = {1094-4087},
	url = {https://opg.optica.org/oe/abstract.cfm?uri=oe-32-26-46251},
	doi = {10.1364/OE.540265},
	language = {EN},
	number = {26},
	urldate = {2026-01-29},
	journal = {Optics Express},
	publisher = {Optica Publishing Group},
	author = {Sobolev, Eli and Volkov, Mikhail and Svirplys, Evaldas and Thomas, John and Witting, Tobias and Vrakking, Marc J. J. and Schütte, Bernd},
	month = dec,
	year = {2024},
	pages = {46251--46258},
}

@article{tsai_nonlinear_2022,
	title = {Nonlinear compression toward high-energy single-cycle pulses by cascaded focus and compression},
	volume = {8},
	url = {https://www.science.org/doi/10.1126/sciadv.abo1945},
	doi = {10.1126/sciadv.abo1945},
	number = {31},
	urldate = {2026-01-29},
	journal = {Science Advances},
	publisher = {American Association for the Advancement of Science},
	author = {Tsai, Ming-Shian and Liang, An-Yuan and Tsai, Chia-Lun and Lai, Po-Wei and Lin, Ming-Wei and Chen, Ming-Chang},
	month = aug,
	year = {2022},
	pages = {eabo1945},
}

@article{descamps_high-power_2021,
	title = {High-power sub-15 fs nonlinear pulse compression at 515 nm of an ultrafast {Yb}-doped fiber amplifier},
	volume = {46},
	copyright = {© 2021 Optical Society of America},
	issn = {1539-4794},
	url = {https://opg.optica.org/ol/abstract.cfm?uri=ol-46-8-1804},
	doi = {10.1364/OL.419683},
	language = {EN},
	number = {8},
	urldate = {2026-01-29},
	journal = {Optics Letters},
	publisher = {Optica Publishing Group},
	author = {Descamps, Dominique and Guichard, Florent and Petit, Stéphane and Beauvarlet, Sandra and Comby, Antoine and Lavenu, Loïc and Zaouter, Yoann},
	month = apr,
	year = {2021},
	pages = {1804--1807},
}

@article{karst_22-w_2023,
	title = {22-{W} average power high pulse energy multipass-cell-based post-compression in the green spectral range},
	volume = {48},
	copyright = {© 2023 Optica Publishing Group},
	issn = {1539-4794},
	url = {https://opg.optica.org/ol/abstract.cfm?uri=ol-48-5-1300},
	doi = {10.1364/OL.482600},
	language = {EN},
	number = {5},
	urldate = {2026-01-29},
	journal = {Optics Letters},
	publisher = {Optica Publishing Group},
	author = {Karst, Maximilian and Pfaller, Pauline and Klas, Robert and Wang, Ziyao and Gierschke, Philipp and Rothhardt, Jan and Limpert, Jens},
	month = mar,
	year = {2023},
	pages = {1300--1303},
}

@article{comby_cascaded_2019,
	title = {Cascaded harmonic generation from a fiber laser: a milliwatt {XUV} source},
	volume = {27},
	copyright = {© 2019 Optical Society of America},
	issn = {1094-4087},
	shorttitle = {Cascaded harmonic generation from a fiber laser},
	url = {https://opg.optica.org/oe/abstract.cfm?uri=oe-27-15-20383},
	doi = {10.1364/OE.27.020383},
	language = {EN},
	number = {15},
	urldate = {2026-01-29},
	journal = {Optics Express},
	publisher = {Optica Publishing Group},
	author = {Comby, A. and Descamps, D. and Beauvarlet, S. and Gonzalez, A. and Guichard, F. and Petit, S. and Zaouter, Y. and Mairesse, Y.},
	month = jul,
	year = {2019},
	pages = {20383--20396},
}

@article{sabbah_ultra-low_2024,
	title = {Ultra-low threshold deep ultraviolet generation in a hollow-core fiber},
	volume = {49},
	issn = {0146-9592, 1539-4794},
	url = {https://opg.optica.org/abstract.cfm?URI=ol-49-11-3090},
	doi = {10.1364/OL.523673},
	language = {en},
	number = {11},
	urldate = {2025-09-26},
	journal = {Optics Letters},
	author = {Sabbah, Mohammed and Harrington, Kerrianne and Murphy, Leah R. and Brahms, Christian and Yerolatsitis, Stephanos and Stone, James M. and Birks, Tim A. and Travers, John C.},
	month = jun,
	year = {2024},
	pages = {3090},
}

@article{klas_unleashing_2025,
	title = {Unleashing {HHG} efficiency: the role of driving pulse duration},
	volume = {7},
	issn = {2662-1991},
	shorttitle = {Unleashing {HHG} efficiency},
	url = {https://doi.org/10.1186/s43074-026-00249-z},
	doi = {10.1186/s43074-026-00249-z},
	language = {en},
	number = {1},
	urldate = {2026-11-04},
	journal = {PhotoniX},
	author = {Klas, Robert and Gebhardt, Martin and Rothhardt, Jan and Limpert, Jens},
	month = may,
	year = {2026},
	pages = {30},
}

@article{sen_few-femtosecond_2026,
	title = {Few-femtosecond photoelectron spectroscopy reveals fundamental photodynamics of the carbon-carbon double bond in ethylene},
	volume = {17},
	copyright = {2026 The Author(s)},
	issn = {2041-1723},
	url = {https://www.nature.com/articles/s41467-026-75782-3},
	doi = {10.1038/s41467-026-75782-3},
	language = {en},
	number = {1},
	urldate = {2026-10-12},
	journal = {Nature Communications},
	publisher = {Nature Publishing Group},
	author = {Sen, Arnab and Neville, Simon P. and Kretschmar, Martin and Yaghoubi Jouybari, Martha and Danylo, Rostyslav and Andrade, José R. C. and Vrakking, Marc J. J. and Stolow, Albert and Nagy, Tamas and Schuurman, Michael S. and Rouzée, Arnaud},
	month = jul,
	year = {2026},
	pages = {8991},
}

@article{maiuri_ultrafast_2020,
	title = {Ultrafast {Spectroscopy}: {State} of the {Art} and {Open} {Challenges}},
	volume = {142},
	issn = {0002-7863},
	shorttitle = {Ultrafast {Spectroscopy}},
	url = {https://doi.org/10.1021/jacs.9b10533},
	doi = {10.1021/jacs.9b10533},
	number = {1},
	urldate = {2026-10-12},
	journal = {Journal of the American Chemical Society},
	author = {Maiuri, Margherita and Garavelli, Marco and Cerullo, Giulio},
	month = jan,
	year = {2020},
	pages = {3--15},
}

@article{travers_optical_2024,
	title = {Optical solitons in hollow-core fibres},
	volume = {555},
	issn = {00304018},
	url = {https://linkinghub.elsevier.com/retrieve/pii/S0030401823009392},
	doi = {10.1016/j.optcom.2023.130191},
	language = {en},
	urldate = {2026-10-12},
	journal = {Optics Communications},
	author = {Travers, John C.},
	month = mar,
	year = {2024},
	pages = {130191},
}

@article{viotti_multi-pass_2022,
	title = {Multi-pass cells for post-compression of ultrashort laser pulses},
	volume = {9},
	issn = {2334-2536},
	url = {https://opg.optica.org/abstract.cfm?URI=optica-9-2-197},
	doi = {10.1364/OPTICA.449225},
	language = {en},
	number = {2},
	urldate = {2026-10-16},
	journal = {Optica},
	author = {Viotti, Anne-Lise and Seidel, Marcus and Escoto, Esmerando and Rajhans, Supriya and Leemans, Wim P. and Hartl, Ingmar and Heyl, Christoph M.},
	month = feb,
	year = {2022},
	pages = {197},
}

@article{travers_high-energy_2019,
	title = {High-energy pulse self-compression and ultraviolet generation through soliton dynamics in hollow capillary fibres},
	volume = {13},
	copyright = {2019 The Author(s), under exclusive licence to Springer Nature Limited},
	issn = {1749-4893},
	url = {https://www.nature.com/articles/s41566-019-0416-4},
	doi = {10.1038/s41566-019-0416-4},
	language = {en},
	number = {8},
	urldate = {2026-10-19},
	journal = {Nature Photonics},
	publisher = {Nature Publishing Group},
	author = {Travers, John C. and Grigorova, Teodora F. and Brahms, Christian and Belli, Federico},
	month = aug,
	year = {2019},
	pages = {547--554},
}

@article{patnaik_progress_2025,
	title = {Progress in the development of a versatile table-top {kHz}-rate laser-plasma accelerator for mixed radiation sources},
	volume = {64},
	issn = {1559-128X, 2155-3165},
	url = {https://opg.optica.org/abstract.cfm?URI=ao-64-18-E152},
	doi = {10.1364/AO.558553},
	language = {en},
	number = {18},
	urldate = {2026-10-26},
	journal = {Applied Optics},
	author = {Patnaik, Anil K. and Dexter, Michael L. and Frische, Kyle D. and Knight, Benjamin M. and Tamminga, Nathaniel and Desai, Ronak and Snyder, Joseph and Orban, Chris M. and Chowdhury, Enam A.},
	month = jun,
	year = {2025},
	pages = {E152},
}

@article{srinivas_high-repetition_2022,
	title = {High-repetition rate attosecond beamline for multi-particle coincidence experiments},
	volume = {30},
	copyright = {© 2022 Optica Publishing Group},
	issn = {1094-4087},
	url = {https://opg.optica.org/oe/abstract.cfm?uri=oe-30-8-13630},
	doi = {10.1364/OE.454553},
	language = {EN},
	number = {8},
	urldate = {2026-10-26},
	journal = {Optics Express},
	publisher = {Optica Publishing Group},
	author = {Srinivas, Hemkumar and Shobeiry, Farshad and Bharti, Divya and Pfeifer, Thomas and Moshammer, Robert and Harth, Anne},
	month = apr,
	year = {2022},
	pages = {13630--13646},
}

@article{pini_3-fs-resolved_2026,
	title = {3-fs-resolved {UV}/{XUV} photoelectron spectroscopy in the gas phase},
	volume = {17},
	copyright = {2026 The Author(s)},
	issn = {2041-1723},
	url = {https://www.nature.com/articles/s41467-026-76602-4},
	doi = {10.1038/s41467-026-76602-4},
	language = {en},
	number = {1},
	urldate = {2026-10-26},
	journal = {Nature Communications},
	publisher = {Nature Publishing Group},
	author = {Pini, Marta and Severino, Stefano and Mai, Lorenzo and Ortolan, Marta and Mocci, Daniele and Colaizzi, Lorenzo and Kotsina, Nikoleta and Nordmann, Joleik and Brahms, Christian and Travers, John C. and Lucchini, Matteo and Borrego-Varillas, Rocío and Aleotti, Flavia and Nenov, Artur and Reduzzi, Maurizio and Nisoli, Mauro},
	month = aug,
	year = {2026},
	pages = {9912},
}

@article{koehler_post-recombination_2021,
	title = {Post-recombination effects in confined gases photoionized at megahertz repetition rates},
	volume = {29},
	copyright = {© 2021 Optical Society of America},
	issn = {1094-4087},
	url = {https://opg.optica.org/oe/abstract.cfm?uri=oe-29-4-4842},
	doi = {10.1364/OE.416237},
	language = {EN},
	number = {4},
	urldate = {2026-10-30},
	journal = {Optics Express},
	publisher = {Optica Publishing Group},
	author = {Koehler, J. R. and Köttig, F. and Schade, D. and Russell, P. St J. and Tani, F.},
	month = feb,
	year = {2021},
	pages = {4842--4857},
}

@article{hu_ultrafast_2026,
	title = {Ultrafast lasers for attosecond science},
	volume = {15},
	copyright = {2026 The Author(s)},
	issn = {2047-7538},
	url = {https://www.nature.com/articles/s41377-025-02121-4},
	doi = {10.1038/s41377-025-02121-4},
	language = {en},
	number = {1},
	urldate = {2026-10-30},
	journal = {Light: Science \& Applications},
	publisher = {Nature Publishing Group},
	author = {Hu, Xijie and Mak, Ka Fai and Zhang, Jinwei and Wei, Zhiyi and Krausz, Ferenc},
	month = jan,
	year = {2026},
	pages = {24},
}

@article{liu_high-repetition-rate_2026,
	title = {High-repetition-rate few-cycle green source generation for sub-optical-cycle two-color {Yb} laser synthesizers},
	volume = {51},
	issn = {0146-9592, 1539-4794},
	url = {https://opg.optica.org/abstract.cfm?URI=ol-51-9-2728},
	doi = {10.1364/OL.599102},
	language = {en},
	number = {9},
	urldate = {2026-10-30},
	journal = {Optics Letters},
	author = {Liu, Yuzhe and Liu, Yifan and Zhou, Hao and Zhang, Aokun and Yang, Senchi and Fang, Shaobo},
	month = may,
	year = {2026},
	pages = {2728},
}

@article{hariton_multipass_2022,
	title = {Multipass spectral broadening and compression in the green spectral range},
	volume = {47},
	copyright = {© 2022 Optica Publishing Group},
	issn = {1539-4794},
	url = {https://opg.optica.org/ol/abstract.cfm?uri=ol-47-5-1246},
	doi = {10.1364/OL.450200},
	language = {EN},
	number = {5},
	urldate = {2026-11-03},
	journal = {Optics Letters},
	publisher = {Optica Publishing Group},
	author = {Hariton, Victor and Wahid, Ammar Bin and Figueira, Gonçalo and Fritsch, Kilian and Pronin, Oleg},
	month = mar,
	year = {2022},
	pages = {1246--1249},
}

@misc{schonberg_efficient_2026,
	title = {Efficient broadband second-harmonic generation in a multi-pass cell},
	url = {http://arxiv.org/abs/2607.03192},
	doi = {10.48550/arXiv.2607.03192},
	language = {en},
	urldate = {2026-11-10},
	publisher = {arXiv},
	author = {Schönberg, Arthur and Rupp, Nikolas and Silva, Ana Oliveira e and Pratolli, Lorenzo and Jiang, Yujiao and Wanie, Vincent and Mullins, Terence and Calegari, Francesca and Heyl, Christoph M.},
	month = jul,
	year = {2026},
	note = {arXiv:2607.03192},
}

@article{klas_ultra-short-pulse_2021,
	title = {Ultra-short-pulse high-average-power megahertz-repetition-rate coherent extreme-ultraviolet light source},
	volume = {2},
	issn = {2662-1991},
	url = {https://doi.org/10.1186/s43074-021-00028-y},
	doi = {10.1186/s43074-021-00028-y},
	language = {en},
	number = {1},
	urldate = {2026-11-03},
	journal = {PhotoniX},
	author = {Klas, Robert and Kirsche, Alexander and Gebhardt, Martin and Buldt, Joachim and Stark, Henning and Hädrich, Steffen and Rothhardt, Jan and Limpert, Jens},
	month = apr,
	year = {2021},
	pages = {4},
}

@article{xia_generation_2008,
	title = {Generation of high energy, 30 fs pulses at 527 nm by hollow-fiber compression technique},
	volume = {16},
	copyright = {© 2008 Optical Society of America},
	issn = {1094-4087},
	url = {https://opg.optica.org/oe/abstract.cfm?uri=oe-16-6-3527},
	doi = {10.1364/OE.16.003527},
	language = {EN},
	number = {6},
	urldate = {2026-11-03},
	journal = {Optics Express},
	publisher = {Optica Publishing Group},
	author = {Xia, J. and Altucci, C. and Amoruso, S. and Bruzzese, R. and Velotta, R. and Wang, X.},
	month = mar,
	year = {2008},
	pages = {3527--3536},
}

@article{zhang_characterizing_2024,
	title = {Characterizing post-compression of {mJ}-level ultrafast pulses via loose focusing in a gas cell},
	volume = {32},
	copyright = {© 2024 Optica Publishing Group},
	issn = {1094-4087},
	url = {https://opg.optica.org/oe/abstract.cfm?uri=oe-32-23-40990},
	doi = {10.1364/OE.539655},
	language = {EN},
	number = {23},
	urldate = {2026-11-06},
	journal = {Optics Express},
	publisher = {Optica Publishing Group},
	author = {Zhang, Fengling and Pelekanidis, Antonios and Karpavicius, Augustas and Gouder, Matthias and Seifert, Jacob and Eikema, Kjeld and Witte, Stefan},
	month = nov,
	year = {2024},
	pages = {40990--41003},
}

@book{arisholm_simulation_2021,
	address = {Norwegian Defence Research Establishment (FFI)},
	edition = {2nd},
	title = {Simulation {System} for {Optical} {Science} ({SISYFOS}) – {Tutorial}},
	isbn = {978-82-464-3337-0},
	author = {Arisholm, Gunnar and Fonnum, Helge},
	month = jun,
	year = {2021},
}


\end{document}